\documentclass[aps,prd,reprint,amsmath,amssymb,longbibliography,nofootinbib]{revtex4-2}
\usepackage[T1]{fontenc}
\usepackage{lmodern,amsmath,amssymb,mathtools,mathrsfs,booktabs,microtype}

\usepackage[hidelinks]{hyperref}
\allowdisplaybreaks[2]
\newcommand{\R}{\mathbb R}
\newcommand{\Hh}{\mathbb H}
\newcommand{\Tr}{\operatorname{Tr}}
\newcommand{\dd}{\mathrm d}
\newcommand{\e}{\mathrm e}
\newcommand{\cS}{\mathcal S}
\newcommand{\cD}{\mathcal D}

\newcommand{\sech}{\operatorname{sech}}

\begin{document}
\title{Universal curvature response of confining strings}
\author{Michael Wilson}
\email{mkwilson3@ualr.edu}
\affiliation{Department of Physics, University of Arkansas at Little Rock, Little Rock, Arkansas, USA}
\begin{abstract}
We derive the leading nonanalytic curvature dependence of the tension of a confining string on an ultrastatic spacetime with spatial sectional curvature $-q^2$. For a stable string with a gapped bulk and only $N_\perp$ gapless transverse displacement modes in flat space, the spatial isometries fix the leading mass of these modes to $q$. Their contribution to the tension is $N_\perp q^2\log(\mu/q)/(4\pi)$, with a coefficient unchanged by local analytic curvature matching and higher soft loops. The curvature susceptibility is therefore logarithmically divergent in the flat-space limit. Under these assumptions, the logarithmic coefficient in four-dimensional pure Yang--Mills theory is $1/(2\pi)$. We relate this coefficient to the flat-space L\"uscher term and construct combinations of Wilson energies that isolate it independently of analytic curvature matching. In compactified center-symmetric SU(3), the classical tension increases with $q$, while its excess over the neutral Neumann Maxwell tension decreases. The microscopic two-channel fluctuation determinant reproduces the universal logarithm and yields an absolutely convergent representation and positive bounds for the finite one-loop curvature coefficient in the flat pole-mass convention.
\end{abstract}
\maketitle
\section{Introduction}\label{sec:intro}
The tension of a confining string is determined by the dynamics that produce confinement. Some properties of the string, however, are fixed by its low-energy spectrum. In flat spacetime the transverse displacement modes determine both the inverse-length correction to the Wilson energy and the logarithmic broadening of the string \cite{AharonyKomargodski,Meyer}. We investigate the response of the string tension to negative spatial curvature and determine which part of this response is independent of the microscopic confinement mechanism.

Consider an ultrastatic spacetime with constant spatial sectional curvature $-q^2$. The reference worldsheet of a static string along a spatial geodesic is intrinsically flat. The geometrical fluctuation operators of relativistic strings are known \cite{LarsenFrolov,ViswanathanParthasarathy}. For Yang--Mills flux tubes in anti-de Sitter spacetime, the nonlinear realization of broken AdS isometries protects the mass of the transverse displacement modes on the AdS$_2$ worldsheet \cite{GabaiI,GabaiII}. In the present ultrastatic geometry, spatial isometries fix the leading displacement mass in the matched long-string theory on a flat worldsheet. We determine the resulting nonanalytic curvature dependence of the Wilson string tension. For a stable string with a gapped bulk and only $N_\perp$ gapless transverse modes in flat spacetime, we obtain, taking the infinite-length limit first,
\begin{equation*}
\sigma(q)-\sigma(0)=q^2\left[\frac{N_\perp}{4\pi}\log\frac{\mu}{q}+c(\mu)\right]+o(q^2).
\end{equation*}
Logarithmic contributions to the tension from worldsheet masses occur in one-loop calculations of holographic confining strings (see Eq.~(6.3) of ref.~\cite{AharonyKarzbrun}). Here the leading mass is fixed by the spatial curvature, and the coefficient of the curvature logarithm is unchanged by local analytic curvature matching and higher soft loops. The curvature susceptibility is singular despite the bulk mass gap. Its leading coefficient is related to the flat-space L\"uscher term and can be isolated by combinations of Wilson energies.

We reproduce the logarithm from the microscopic fluctuation determinant in center-symmetric SU(3) gauge theory on $\R_t\times\Hh^2_{1/q}\times S^1_\ell$ with a massive periodic adjoint fermion. The infrared behavior of gauge theories at negative curvature was studied by Callan and Wilczek \cite{CallanWilczek}. In the reduced gauge theory the Wilson slope depends on the electric boundary sector even at zero monopole fugacity. The classical tension increases with $q$, while its excess over the neutral no-flux Maxwell tension decreases. We calculate the two-channel determinant through its first nonanalytic and analytic curvature terms, obtaining analytic bounds on the finite term in the flat pole-mass convention.

Sections~\ref{sec:universal} and \ref{sec:observables} derive the infrared response and its relation to Wilson energies. Sections~\ref{sec:theory} and \ref{sec:loop} obtain the classical and one-loop microscopic responses. The result concerns stable confining strings; with dynamical fundamental quarks string breaking \cite{Bulava} precludes the same nonzero ground-state infinite-length tension.
\section{Universal curvature response}\label{sec:universal}
\subsection{Geometry and Wilson energy}
Consider $\R_t\times\Hh^{N_\perp+1}_{1/q}$, possibly times a small flat circle on which the string is uniform. The two static sources are separated by proper distance $L$ on a spatial geodesic. In the Euclidean theory let
\begin{equation}\label{eq:obs}
\begin{aligned} W_q(T,L)&=\frac{1}{N_c}\operatorname{tr}P\exp\left(ig_4\oint_{C_{T,L}}A_\mu\dd x^\mu\right),\\
V_q(L)&=-\lim_{T\to\infty}\frac{\log\langle W_q(T,L)\rangle}{T}.\end{aligned}
\end{equation}
\begin{equation}
\sigma(q)=\lim_{L\to\infty}\frac{V_q(2L)-V_q(L)}{L}.
\end{equation}
The reference sheet has proper area $TL$. A source-local counterterm is independent of separation and drops out of the slope. We assume that a stable confining sector persists for weak curvature, that the bulk is gapped, and that the only gapless string fields at $q=0$ are its $N_\perp$ noncompact transverse displacements. The Wilsonian action at a fixed scale below other gaps is assumed local and covariant, with an expansion analytic in ambient curvature. We consider a parity-even theory with no preferred normal vector. In particular the uncompactified theory with two transverse modes is conditional on these premises. The compactified model in section~\ref{sec:theory} provides a semiclassical realization with one displacement mode.

\subsection{Isometry identity in the matched string theory}
Let $X^A$ be the proper normal coordinates of the embedding near the central geodesic ($A=1,\ldots,N_\perp$), and $y=|X|$. Embed the spatial hyperboloid in a flat space with one negative direction:
\begin{align}
 -(Z^0)^2+(Z^1)^2+\sum_A(Z^{A+1})^2&=-q^{-2},\\
 Z^0&=q^{-1}\cosh(qy)\cosh(qx),\\
 Z^1&=q^{-1}\cosh(qy)\sinh(qx),\\
 Z^{A+1}&=q^{-1}\sinh(qy)X^A/y.
\end{align}
A boost mixing $Z^0$ and $Z^{A+1}$ and a rotation mixing $Z^1$ and $Z^{A+1}$ produce infinitesimal normal displacements proportional to $\cosh(qx)$ and $\sinh(qx)$ at $X=0$. Both isometries carry the central geodesic into another geodesic. A covariantly matched local action carries a stationary sheet into a stationary sheet under the transformation, including the transformed endpoints. Therefore these deformations solve the linearized bulk equation. They are Jacobi fields, not normalizable excitations of a fixed-endpoint string \cite{CapovillaGuven}.

Match at a fixed scale $\mu_{\mathrm{ws}}$ below all nontranslational gaps and the worldsheet interaction scale, with $q\ll\mu_{\mathrm{ws}}$; we require the same symmetry-preserving sector to persist at sufficiently weak curvature. Normalize the displacement $\pi^A$ by the common flat kinetic coefficient. Time and longitudinal translations and the transverse symmetry give a diagonal quadratic kernel $\mathcal P(\omega,k;s)$, $s=q^2$. The two static deformations imply
\begin{equation}\label{eq:wardEFT}
 \mathcal P(0,iq;s)=0.
\end{equation}
In the analytic Wilsonian derivative expansion, write $\mathcal P(0,k;s)=a(s)+b(s)k^2+O(k^4)$. Equation~\eqref{eq:wardEFT} fixes $a(s)=s b(s)+O(s^2)$, with fixed inverse matching scales understood in the remainder. At $s=0$ boosts along the string give a common unit temporal and spatial kinetic coefficient in canonical normalization. Consequently
\begin{equation}\label{eq:protectedmass}
 \mathcal P(\omega,k;s)=\omega^2+k^2+s+O(p^4,sp^2,s^2),\qquad p^2=\omega^2+k^2.
\end{equation}
The area action gives the same result independently. The reference sheet has flat induced metric, with $g_{xx}=1+s|X|^2+O(s^2|X|^4)$ in normal coordinates. Its second variation is the free two-dimensional action with mass squared $s$. Equation~\eqref{eq:wardEFT} extends this leading mass relation to the matched action, including higher derivative operators. Equation~\eqref{eq:wardmicro} is its microscopic realization in the monopole wall.

\subsection{Local curvature operators and higher soft loops}
The long-string action permits ambient curvature contractions with tangent and normal projectors, intrinsic curvature and invariants of the second fundamental form, in addition to the area term \cite{AharonyKomargodski,GabaiII}. Redundant operators can be traded using the Gauss relations. Curvature contractions on a constant-displacement sheet with one time and one unit spatial tangent are independent of the normal offset; the background has constant spatial sectional curvature and zero time curvature. They can shift the tension at order $s$, but their displacement dependence at this order comes only from the area factor. Thus their quadratic displacement potential starts at $s^2 X^2$, and derivative terms start at $s(\partial X)^2$. The intrinsic curvature with its boundary completion is an Euler term. The second fundamental form has order $\partial^2X$ or $sX$ near the geodesic. In a parity-even action with no preferred normal vector its purely extrinsic terms begin quadratically. These operators contribute to the kernel at order four in the counting of \eqref{eq:protectedmass} or higher.

In particular there is no independent weight-two interaction of the form $s(\pi^2)^n$, $n\geq2$: the order-$s$ constant-displacement area density is quadratic in the physical normal offset. The area interactions beyond the Gaussian action have the forms $(\partial\pi)^4$, $s\pi^2(\partial\pi)^2$ and $s^2(\pi^2)^2$ with coefficients suppressed by the string scale; transverse metric terms have the same counting. The flat shift symmetry gives the free infrared fixed point of the noncompact displacements. The leading curvature mass in \eqref{eq:wardEFT} is therefore fixed by the flat-space kinetic normalization. Local curvature operators can shift the tension at order $s$, but their contributions to the displacement kernel enter at higher order. To determine whether the interactions modify the curvature logarithm, we now consider the infrared power counting.

Assign one soft power to a derivative or to $q$, and zero to a canonical two-dimensional field. A connected soft vacuum graph with $I$ internal lines, $V$ vertices and $\mathcal L$ loops has degree
\begin{equation}\label{eq:powercount}
 2\mathcal L-2I+\sum_v d_v=2+\sum_v(d_v-2),
\end{equation}
up to logarithms, where $d_v$ is the soft degree of the vertex. Beyond the two-derivative kernel every bulk interaction has $d_v\geq4$. Interacting soft graphs therefore begin at order four. In mixed hard--soft graphs the hard subgraph expands into matched local operators. At order two these are an analytic vacuum energy and the kinetic and mass terms related by the Ward identity. Massive bulk and massive defect degrees of freedom have regular first curvature derivatives in this matching. Vacuum gravitational counterterms cancel in the normalized Wilson loop, and local endpoint energies do not contribute to the infinite-length slope. Hence none of these contributions generates a second order-$q^2\log q$ term. Equivalently, irrelevant interactions in the range $q\ll p\ll\mu_{\mathrm{ws}}$ change the curvature response per logarithmic momentum interval by positive powers of momentum over fixed scales (possibly with logarithms), which are integrable at the lower end. The argument holds to every order in the local long-string loop and derivative expansions, under the stated gap and symmetry assumptions.

\subsection{Nonanalytic curvature dependence of the tension}
The only order-two nonanalytic term is thus the Gaussian energy of $N_\perp$ modes with mass $q$ to leading order. A fixed longitudinal cutoff gives
\begin{align}
 \Delta\sigma_G(q)&=\frac{N_\perp}{2}\int_{-\mu_{\mathrm{ws}}}^{\mu_{\mathrm{ws}}}\frac{\dd k}{2\pi}(\sqrt{k^2+q^2}-|k|)\notag\\
 &=\frac{N_\perp}{4\pi}\big[\mu_{\mathrm{ws}}\sqrt{\mu_{\mathrm{ws}}^2+q^2}-\mu_{\mathrm{ws}}^2\notag\\ &\qquad+q^2\operatorname{arsinh}(\mu_{\mathrm{ws}}/q)\big].\label{eq:gaussian}
\end{align}
With a Euclidean circular cutoff $\Lambda$, differentiation of the same Gaussian determinant in $s=q^2$ gives $N_\perp\log[(\Lambda^2+s)/s]/(8\pi)$. Integration from $s=0$ reproduces the coefficient in \eqref{eq:gaussian}, differing only by analytic terms at order $s$. All analytic terms can be included in the coefficient $c(\mu)$ of a local curvature response. With the infinite-length limit taken first,
\begin{equation}\label{eq:universal}
 \boxed{\sigma(q)-\sigma(0)=q^2\left[\frac{N_\perp}{4\pi}\log\frac\mu q+c(\mu)\right]+o(q^2).}
\end{equation}
The reference scale $\mu$ need not be a physical sharp cutoff; in the compactified model it is convenient to use $\mu=m$. Changing $\mu$ to $\mu'$ shifts $c$ by $-N_\perp\log(\mu'/\mu)/(4\pi)$. The logarithm is positive and dominates the analytic contribution at sufficiently small $q$ at fixed microscopic parameters. This is a statement about the total tension in a persistent gapped confining sector. It does not assert a sign for its monopole-subtracted excess or for arbitrary curvature.
In particular the difference-quotient susceptibility with respect to $s=q^2$ is
\begin{equation}\label{eq:susceptibility}
 \chi(s)=\frac{\sigma(\sqrt{s})-\sigma(0)}{s}
 =\frac{N_\perp}{8\pi}\log\frac{\mu^2}{s}+c(\mu)+o(1).
\end{equation}
Its divergence is due to the massless displacement modes, not to a closing of the bulk gap.

\section{Curvature response of Wilson energies}\label{sec:observables}
\subsection{Curvature combinations of the string tension}
The logarithm in \eqref{eq:universal} can be isolated without calculating the finite coefficient $c(\mu)$. A three-curvature combination of the same Wilson tensions cancels both the constant and analytic quadratic terms:
\begin{equation}\label{eq:three}
 \lim_{q\to0^+}\frac{\sigma(2q)-4\sigma(q)+3\sigma(0)}{q^2}=-\frac{N_\perp\log2}{\pi}.
\end{equation}
It is essential to use the same microscopic parameters and boundary prescription at each curvature and extract the slope at $qL\gg1$. More generally, for fixed $\lambda_i\geq0$ and weights $a_i$ with $\sum_i a_i=\sum_i a_i\lambda_i^2=0$, direct substitution into \eqref{eq:universal} gives
\begin{equation}\label{eq:generalcurvature}
 \lim_{q\to0^+}\frac{\sum_i a_i\sigma(\lambda_i q)}{q^2}
 =-\frac{N_\perp}{4\pi}\sum_i a_i\lambda_i^2\log\lambda_i,
\end{equation}
with $\lambda_i^2\log\lambda_i=0$ at $\lambda_i=0$. \subsection{Finite-length Wilson energies}\label{sec:finlength}
There is a second way to isolate the coefficient that does not require extracting a slope at positive curvature. For fixed endpoints on a long string, the leading displacement modes obey Dirichlet conditions \cite{AharonyField}. Their frequencies are $\omega_n=\sqrt{(n\pi/L)^2+s}$. Differentiating their vacuum energy with respect to $s=q^2$ at $s=0$ gives, with a fixed proper momentum cutoff,
\begin{equation}\label{eq:harmonicsum}
 \left.\partial_s V_{\sqrt{s},G}(L)\right|_{s=0}=\frac{N_\perp L}{4\pi}\sum_{n\leq\mu L/\pi}\frac1n.
\end{equation}
After matching, the length-enhanced part is $N_\perp L\log(\mu L)/(4\pi)$ plus a term proportional to $L$. The same harmonic sum occurs in the integrated displacement variance responsible for the logarithmic broadening of a flat flux tube \cite{Meyer}. The insertion in the Hamiltonian is $\sigma(0)s\int\dd x\,|X|^2/2$ to the leading order in derivatives, and the Feynman--Hellmann relation identifies its logarithmic response with that variance. The flat string tension cancels between the mass insertion and the canonical fluctuation normalization.

Define the three-length energy
\begin{equation}\label{eq:Bq}
 B_q(L)=V_q(4L)-3V_q(2L)+2V_q(L).
\end{equation}
Both endpoint terms and terms proportional to length cancel at each curvature. At fixed $L$ differentiate before taking the large-$L$ limit. Equation~\eqref{eq:harmonicsum} gives
\begin{equation}\label{eq:finiteidentity}
 \boxed{\lim_{L\to\infty}\frac{\left.\partial_s B_{\sqrt{s}}(L)\right|_{s=0}}{2L\log2}=\frac{N_\perp}{4\pi}.}
\end{equation}
Subleading worldsheet derivatives and local boundary operators give inverse-length suppressed contributions after matching, assuming pinned endpoints without extra gapless degrees of freedom. The derivative-first observable has a different order of limits from \eqref{eq:three}. Both coefficients follow from the same symmetry-fixed insertion. Writing the flat Wilson energy as $V_0(L)=\sigma(0)L+\mu_0-A/L+\cdots$ and the leading nonanalytic curvature response as $Bq^2\log(\mu/q)$, the Gaussian displacement spectrum gives
\begin{equation}\label{eq:luscherrelation}
 A=\frac{\pi N_\perp}{24},\qquad B=\frac{N_\perp}{4\pi},\qquad \frac BA=\frac{6}{\pi^2}.
\end{equation}
Equivalently,
\begin{align}
 &\lim_{q\to0^+}\frac{\sigma(q)-\sigma(0)}{q^2\log(\mu/q)}\notag\\
 &\qquad=-\frac{6}{\pi^2}\lim_{L\to\infty}L\,[V_0(L)-\sigma(0)L-\mu_0].\label{eq:luscherwilson}
\end{align}
The coefficient of the nonanalytic curvature response is thus determined by that of the inverse-length correction to the Wilson energy in flat spacetime. Neither the flat string tension nor the analytic curvature response enters this relation.

The massive Dirichlet determinant is known in the context of rigidity corrections \cite{CaselleRigidity}. Here the mass is that of the curvature-induced displacement mode. The leading finite-length crossover follows from the Gaussian theory. For $q>0$, the proper-time representation of the Dirichlet mode sum, with the bulk and endpoint terms removed, follows from
\begin{equation}
 \sum_{n\geq1}\e^{-\tau(n\pi/L)^2}
 =\frac{L}{2\sqrt{\pi\tau}}-\frac12
 +\frac{L}{\sqrt{\pi\tau}}\sum_{j\geq1}\e^{-j^2L^2/\tau}.
\end{equation}
The first two terms contribute only a bulk energy density and an endpoint energy. The remaining energy is $-N_\perp L/(4\pi)$ times $\sum_{j\geq1}\int_0^\infty\dd\tau\,\tau^{-2}\e^{-q^2\tau-j^2L^2/\tau}$. This integral equals $2qK_1(2jqL)/(jL)$ and gives the Casimir energy
\begin{equation}\label{eq:casimir}
 V_{q,\mathrm{Cas}}(L)=-\frac{N_\perp q}{2\pi}\sum_{n\geq1}\frac{K_1(2nqL)}n .
\end{equation}
Here $K_\nu$ denotes the modified Bessel function. In the double-scaling limit $L\to\infty$, $q\to0$, $x=qL$ fixed, all local energy and intercept terms drop out of \eqref{eq:Bq}. Let $C(x)=\sum_{n\geq1}K_1(2nx)/n$. Then
\begin{equation}\label{eq:Bscale}
 L B_q(L)\longrightarrow-\frac{N_\perp x}{2\pi}\big[C(4x)-3C(2x)+2C(x)\big].
\end{equation}
It approaches $-\pi N_\perp/32$ as $x\to0$ and vanishes exponentially at large $x$. This crossover is independent of local matching in the double-scaling limit.

\section{Semiclassical Yang--Mills realization}\label{sec:theory}
The preceding result is determined by the infrared spectrum of the confining string. To calculate the curvature response arising from a microscopic confinement mechanism, we consider center-symmetric SU(3) gauge theory with a compact spatial direction. In the semiclassical regime the fundamental flux tube is described by a domain wall of the dual-photon theory, whose classical profile and fluctuation spectrum can be obtained explicitly in flat spacetime.

\subsection{Dual photons and the fundamental wall}
We set $\hbar=c=1$ and use signature $(-,+,+,+)$. On $\R_t\times\Hh^2_{1/q}\times S^1_\ell$ the spatial hyperbolic metric in geodesic normal coordinates is
\begin{equation}\label{eq:fermi}
\dd s^2(\Hh^2_{1/q})=\dd y^2+w(y)^2\dd x^2,\qquad w(y)=\cosh(qy).
\end{equation}
We use the center-preserving sector obtained by removing the spatial regulator at fixed source separation, with finite energy above the vacuum in the positive-fugacity reduced theory. The boundary prescription and microscopic parameters are held fixed in the curvature comparison. The limit $L\to\infty$ precedes $q\to0$ in the tension expansion.
The microscopic Lagrangian is the minimally coupled renormalizable Yang--Mills theory with a positive-mass adjoint Dirac fermion, periodic on the spatial circle, at $\theta=0$. There is no dynamical matter of nonzero center charge. Let $g_\ell=g_4(1/\ell)$. For small $g_\ell$ and a fixed sufficiently small positive $M_f\ell$ in the center-symmetric region \cite{MyersOgilvie,PoppitzNotes}, the holonomy has evenly spaced eigenvalues. The charged vectors, fermions and holonomy fluctuations are gapped; denote the smallest of their masses by $M_h$. In particular the charged vector scale is of order $2\pi/(3\ell)$. We work away from a holonomy stability boundary, so the weak hard-curvature corrections do not close its perturbative gap. The assumptions of the calculation are
\begin{equation}\label{eq:hierarchy}
 \begin{gathered} m,q\ll\mu_b=\epsilon K\ll K\ll M_h,\\ 0<\epsilon\ll1\ \text{fixed},\qquad K\sim\frac{g_\ell^2}{\ell}.\end{gathered}
\end{equation}
$K$ is the matched flat dual-photon stiffness, and $m$ will denote the flat dual-photon pole mass. The semiclassical limit at finite curvature ratio is $g_\ell\to0$ with $r=q/m$ fixed (or in a fixed bounded interval). We do not take $q$ of order the charged vector scale. The radius may nevertheless be smaller than the flux-tube width.

Abelianization leaves two compact photons. We use dual coordinates $\boldsymbol\varphi=(\varphi_1,\varphi_2,\varphi_3)$ with $\sum_i\varphi_i=0$, the Euclidean norm on this color plane and identifications by $2\pi$ times the weight lattice. The two simple-root and affine-root monopoles have common leading action $S_0=8\pi^2/(3g_\ell^2)$. The positive adjoint mass saturates their fermion zero modes. At $\theta=0$ the leading bosonic amplitudes are positive and equal by the center-symmetric cyclic symmetry. The Euclidean reduced action on $\R_\tau\times\Hh^2_{1/q}$ is
\begin{equation}\label{eq:dual}
 \begin{aligned} S_{\mathrm{dual}}=\int\dd^3x\sqrt{g_3}\bigg[&\frac K2|\nabla\boldsymbol\varphi|^2\\ &+\zeta\sum_{i<j}\big(1-\cos(\varphi_i-\varphi_j)\big)\bigg]+\cdots .\end{aligned}
\end{equation}
The kinetic coefficient has dimension one and $\zeta$ has dimension three. At tree level both masses are $m^2=3\zeta/K$, since $\sum_{i<j}(\varphi_i-\varphi_j)^2=3|\boldsymbol\varphi|^2$. At one loop this relation includes the flat mass counterterm in section~\ref{sec:loop}. The flat parameters absorb the perturbative hard matching and the flat normalization of a single monopole amplitude. In the standard dilute saddle expansion,
\begin{equation}\label{eq:exponential}
 \frac{m}{K}=\exp[-S_0/2+o(S_0)].
\end{equation}
The ellipsis in \eqref{eq:dual} denotes higher magnetic events, derivative operators and hard curvature corrections. Appendix~\ref{app:matching} gives the power counting used to neglect these contributions through order $m^2$ in the tension. This is an asymptotic statement at fixed $r$, not a numerical estimate at a specified four-dimensional coupling.

A fundamental Wilson source imposes a dual winding $2\pi\boldsymbol\mu$, where
\begin{equation}\label{eq:weight}
 \boldsymbol\mu=\frac{1}{3}(2,-1,-1),\qquad |\boldsymbol\mu|^2=\frac23.
\end{equation}
It can be changed by a root through adjoint screening, but its center charge cannot be removed. A change of the auxiliary surface used to define the winding is a compact-field identification. The tension is not an independent energy assigned to this surface.

\subsection{Reduction of the Wilson energy to a wall}\label{sec:wilsonproof}
In the finite-energy sector the fundamental Wilson slope reduces to the minimum normal-wall energy. The two-component color minimization is attained by $\boldsymbol\varphi=\boldsymbol\mu f_q$ even allowing root-lattice screening (appendix~\ref{app:wall}). Thus
\begin{equation}\label{eq:wallfunctional}
 \begin{aligned}\sigma_{\rm cl}(q)&=\frac{2K}{3}\min_{\substack{f(-\infty)=0\\f(+\infty)=2\pi}}\\ &\quad\times\int_{\R}\dd y\,w(y)\left[\frac12 f'^2+m^2(1-\cos f)\right].\end{aligned}
\end{equation}
At $q=0$ the profile $f_0=4\arctan\e^{my}$ gives $\sigma_{\rm cl}(0)=16Km/3$. The curvature comparison at fixed $K,m$ is the leading term of the matched microscopic comparison. Higher-order changes of the coefficients are discussed in appendix~\ref{app:matching}.

\subsection{The Maxwell comparison sector}\label{sec:maxwell}
Negative spatial curvature modifies the Wilson energy even in the absence of monopoles. To distinguish this geometrical response from that associated with the monopole potential, we set the fugacity to zero in the reduced theory at separations large relative to the microscopic compactification scales. The resulting Maxwell energy depends on the electric boundary condition at hyperbolic infinity. We denote the proper source separation by $d$ and keep the Maxwell stiffness equal to $K$ in \eqref{eq:dual}. Zero fugacity denotes a comparison theory, not a variation of the microscopic adjoint mass within the center-symmetric family. Define
\begin{equation}\label{eq:gamma}
 \gamma=2\pi K|\boldsymbol\mu|^2=\frac{4\pi K}{3}.
\end{equation}
The static energy in two spatial dimensions is conformally invariant. On the Poincar\'e disk with metric $4|\dd Z|^2/[q^2(1-|Z|^2)^2]$, the two neutral-pair potentials are, up to a separation-independent constant,
\begin{align}
 V_D(d)&=\gamma\log\left[\frac{2}{qa_0}\tanh\frac{qd}{2}\right],\label{eq:VD}\\
 V_N(d)&=\gamma\log\left[\frac{\sinh(qd)}{qa_0}\right].\label{eq:VN}
\end{align}
Here $a_0$ is a fixed proper source-core cutoff; $D$ means fixed electrostatic potential and $N$ means vanishing normal electric flux. On the disk the Green functions are
\begin{align}
G_D(Z,Z')&=-\frac{1}{2\pi}\log\left|\frac{Z-Z'}{1-\overline{Z'}Z}\right|,\\
G_N(Z,Z')&=-\frac{1}{2\pi}\log\left|(Z-Z')(1-\overline{Z'}Z)\right|.
\end{align}
The constant normal derivative of the Neumann kernel cancels for neutral sources. For $Z=\pm a$, $a=\tanh(qd/4)$, the coordinate cutoff is $qa_0(1-a^2)/2$; evaluating the two pair energies including these self-energies gives the displayed expressions. Differentiation gives
\begin{equation}\label{eq:FNFD}
 \begin{gathered} F_D(d)=\gamma q\operatorname{csch}(qd),\\ F_N(d)=\gamma q\coth(qd),\\ \sigma_D=0,\qquad\sigma_N=\gamma q.\end{gathered}
\end{equation}
The difference $V_N-V_D=2\gamma\log\cosh(qd/2)$ is the energy of the extra harmonic field needed to impose the no-flux condition. Both potentials reduce to $\gamma\log(d/a_0)$ in the flat limit at fixed $d$. The leading differences in the reduced forces are
\begin{equation}\label{eq:reducedforce}
 \begin{aligned} F_D-\frac\gamma d&=-\frac{\gamma q^2d}{6}+O(q^4d^3),\\ F_N-\frac\gamma d&=\frac{\gamma q^2d}{3}+O(q^4d^3).\end{aligned}
\end{equation}
\subsection{The sector selected as the fugacity tends to zero}\label{sec:maxwelllimit}
The finite-energy condition for $m>0$ imposes constant compact boundary trace on the disk. In the dual description the static electric field is proportional to the Hodge dual of $\dd\boldsymbol\varphi$. Constant trace therefore corresponds to vanishing normal electric flux, not fixed electrostatic potential. Dropping the monopole potential from the energy gives a lower bound by the Maxwell minimum in that sector. For the upper bound use its harmonic dual field as a trial configuration. Away from the regulated sources it differs from a vacuum copy by $O(1-|Z|)$ near the circle at infinity. Its monopole energy is integrable against the hyperbolic volume element and is $O_d(Km^2)$ at fixed $q,d,K$ and core prescription. Consequently the classical potentials obey
\begin{equation}\label{eq:masslesslimit}
 \lim_{m\to0^+}V_{q,m}^{\rm cl}(d)=V_N(d),
\end{equation}
with compatible additive subtractions. The slope calculated from \eqref{eq:wallfunctional} has the same zero-fugacity limit, as shown below. Taking $m\to0^+$ after removing the spatial regulator thus gives the no-flux Maxwell sector. The limit with $d\to\infty$ taken first agrees for the slope in this sector. If $m=0$ is imposed before regulator removal with fixed electrostatic potential, the decaying Green function instead gives $V_D$. The distinction is a change of infrared prescription, not a noncommutativity of the two limits within the fixed no-flux sector.

\subsection{Monotonicity of the monopole excess}\label{sec:curve}
The Euler equation for \eqref{eq:wallfunctional} is
\begin{equation}\label{eq:wallode}
 f_q''+q\tanh(qy)f_q'=m^2\sin f_q.
\end{equation}
The minimizing profile is increasing and centered, with $f_q(0)=\pi$; existence and uniqueness are established in appendix~\ref{app:wall}. For weak curvature the centered flat solution has an invertible normal Hessian on the odd subspace. Stationarity makes the leading curvature correction the explicit variation of the metric weight in \eqref{eq:wallfunctional}. Thus
\begin{equation}\label{eq:weakS}
\sigma_{\rm cl}(q)-\sigma_{\rm cl}(0)=\frac{2\pi^2 K}{9m}q^2+O(Kq^4/m^3),
\end{equation}
using $\int_{\R}\dd u\,u^2\sech^2u=\pi^2/6$. Indeed, the substitution $z=(1+\tanh u)/2$ gives $\int\dd u\,\e^{a u}\sech^2u=2\mathrm B(1+a/2,1-a/2)=\pi a/\sin(\pi a/2)$ for $|\operatorname{Re}a|<2$; the second derivative at zero gives the moment.

For arbitrary $r=q/m>0$ introduce $a=\pi/2$, $\lambda=r^{-2}$ and $\vartheta=\arcsin\tanh(qy)$. The normalized functional becomes
\begin{equation}\label{eq:Sfunctional}
\begin{aligned} \cS(r)&=\frac{\sigma_{\rm cl}(q)}{\sigma_{\rm cl}(0)}\\ &=\frac r8\min_f\int_{-a}^a\dd\vartheta\left[\frac12 f_\vartheta^2+\lambda\sec^2\vartheta(1-\cos f)\right].\end{aligned}
\end{equation}
The reduced Maxwell slope is $\gamma q$. Differentiation on the minimizing wall gives the inequalities (appendix~\ref{app:wall})
\begin{equation}\label{eq:monotone}
\boxed{-\gamma<\partial_q\sigma_{\rm ex}<0,\qquad 0<\partial_q\sigma_{\rm cl}<\gamma,\qquad\gamma=\frac{4\pi K}{3},}
\end{equation}
where $\sigma_{\rm ex}=\sigma_{\rm cl}-\gamma q$. The same variational problem gives the excess and its large-$r$ limit:
\begin{equation}\label{eq:excessineq}
0<\sigma_{\rm ex}(q)<\sigma_{\rm cl}(0),\qquad \sigma_{\rm ex}(q)\sim\gamma m^2/q\quad(q/m\to\infty).
\end{equation}
The classical string tension therefore increases as the curvature radius decreases, while its excess over the Maxwell tension decreases. The enhancement of the total Wilson tension is not accompanied by an enhancement of the monopole excess. The subtraction compares distinct theories at fixed matched parameters and is not a decomposition of local energy densities; it does not imply a reduction of the monopole fugacity or deconfinement. The large-ratio limit is that of the reduced functional, not an extrapolation to the microscopic hard scale.
\subsection{Wilson observables in the Maxwell comparison sector}
In the comparison convention just specified, imposing also $\sum_i a_i\lambda_i=0$ removes a linear Maxwell subtraction. Thus a nonzero logarithmic moment of the weights is the only additional condition for extracting the universal coefficient. If the Maxwell slope is subtracted from $\sigma(q)$, there is also a linear term $-\gamma q$ in the expansion of the resulting excess. The following combination annihilates constant, linear and quadratic powers of $q$:
\begin{equation}\label{eq:four}
 \boxed{\lim_{q\to0^+}\frac{\sigma(4q)-6\sigma(2q)+8\sigma(q)-3\sigma(0)}{q^2}=-\frac{2N_\perp\log2}{\pi}.}
\end{equation}
It therefore gives the same limit for the total slope and the Maxwell-subtracted slope. The square-root nonanalyticity of the Maxwell baseline as a function of $|R|$ is distinct from the infrared quantum logarithm. Indeed, defining the full tension excess $\sigma_{\rm ex}^{\rm full}(q)=\sigma(q)-\gamma q$ within the stated comparison convention gives
\begin{equation}
 \sigma_{\rm ex}^{\rm full}(q)-\sigma_{\rm ex}^{\rm full}(0)=-\gamma q+\frac{q^2}{4\pi}\log\frac mq+c(m)q^2+o(q^2).
\end{equation}
This local weak-curvature result is consistent with the all-curvature classical inequality \eqref{eq:excessineq}.

For extraction at finite $q$ in the compactified semiclassical regime, the residual classical contribution to the numerator in \eqref{eq:three} is $O(Kq^4/m^3)$ by \eqref{eq:weakS}. The sufficient condition $q/m\ll\sqrt{m/K}$ suppresses it relative to the order-$q^2$ quantum signal. This is a finite-curvature restriction, not a change of the limiting coefficient.
\subsection{Microscopic displacement spectrum}\label{sec:spectrum}
Use orthonormal color directions $e_1=(2,-1,-1)/\sqrt6$ and $e_2=(0,1,-1)/\sqrt2$ and canonically normalize the fluctuations by $\sqrt K$. The projected Hessian of the three monopole terms is diagonal on the wall. In the weighted normal Hilbert space with measure $w\dd y$, the two Euclidean inverse propagators at frequency $\omega$ and longitudinal momentum $k$ are
\begin{align}
 \mathscr L_{1,q}(\omega,k)&=\omega^2+k^2w^{-2}\notag\\ &\quad-w^{-1}\partial_y(w\partial_y)+m^2\cos f_q,\label{eq:weighted1}\\
 \mathscr L_{2,q}(\omega,k)&=\omega^2+k^2w^{-2}\notag\\ &\quad-w^{-1}\partial_y(w\partial_y)+\frac{m^2}{3}(2+\cos f_q).\label{eq:weighted2}
\end{align}
The orthogonal channel is bounded below by $m^2/3$ at real $k$ and $\omega=0$. At $q=0$ the first operator in the normal direction is
\begin{equation}\label{eq:PT}
 \begin{gathered}-\partial_y^2+m^2[1-2\sech^2(my)]=A^\dagger A,\\ A=\partial_y+m\tanh(my).\end{gathered}
\end{equation}
The reversed product is the free massive operator. Its sole gapless bound state is proportional to $f_0'$, and the continuum begins at $m^2$ in squared frequency. The second channel is a P\"oschl--Teller operator with depth $2m^2/3$; its bound state has squared mass $m^2(\sqrt{33}-1)/6$ and its continuum starts at $m^2$. Translation along the small circle acts trivially on the leading wall, which is uniform around that circle. There is no second translational zero mode. Nonzero circle momentum and the fields eliminated at the hard scale remain gapped under \eqref{eq:hierarchy}.

Differentiating \eqref{eq:wallode} with $P=w'/w$ gives $P'=q^2/w^2$ and the identity
\begin{equation}\label{eq:wardmicro}
 \mathscr L_{1,q}(0,iq)f_q'=0.
\end{equation}
It is a static identity at imaginary momentum, not a physical zero-frequency state at real $k$. Since $f_q'>0$, the operator at $(0,iq)$ factorizes as $A_q^\dagger A_q$ with $A_q=\partial_y-f_q''/f_q'$ and adjoint in the weighted measure. For real $k$ it differs by $(k^2+q^2)w^{-2}$ (and the nonnegative $\omega^2$). This also verifies stability of the leading wall in the first channel.

For $q\ll m$, projection onto the normalized $f_q'$ gives the light-mode kernel $\omega^2+v_q^2(k^2+q^2)$ before mixing with the gapped complement, where
\begin{equation}\label{eq:velocity}
 v_q^2=\frac{\int\dd y\,w^{-1}f_q'^2}{\int\dd y\,wf_q'^2}=1-\frac{\pi^2q^2}{12m^2}+o(q^2/m^2).
\end{equation}
The coefficient follows from the second moment of $f_0'^2$; the leading shape variation cancels in the ratio. The off-diagonal mixing starts at two insertions of $(k^2+q^2)w^{-2}$, with off-diagonal matrix elements of $w^{-2}-1$ of order $q^2/m^2$ on the localized state. Consequently the physical mass satisfies $M_{\rm wall}^2/q^2\to1$. At Gaussian order the correction in \eqref{eq:velocity} also gives the first finite-width contribution to the small-$q$ gap.

\paragraph{Displacement modes and the continuum.}
The unitary change of normal measure $\psi=w^{1/2}\delta\varphi$ transforms the common kinetic operator to
\begin{equation}\label{eq:D0}
 D_0=-\partial_y^2+\omega^2+m^2+\frac{q^2}{4}+\left(k^2+\frac{q^2}{4}\right)w^{-2}.
\end{equation}
Writing $c(y)=m^2(\cos f_q-1)$, the wall operators are $D_j=D_0+U_j$, with $U_1=c$ and $U_2=c/3$. For $q>0$ the continuum threshold in squared physical frequency is $m^2+q^2/4$ at each fixed $k$. On the positive half-line the decaying tail angle $2\pi-f_q$ is bounded by the harmonic tail with the same central value $\pi$: its weighted Laplacian is nonnegative, and the endpoint comparison follows from the maximum principle. Therefore $-U_1\leq 2m^2w^{-2}$. The relative potential above the continuum threshold is nonnegative for all real $k$ if $q\geq2\sqrt2m$ in the first channel, or $q\geq\sqrt{8/3}m$ in the second. In these ranges there is no bound mode below the threshold. Both isolated flat-space levels persist at sufficiently small curvature by the gap to the continuum at $k=0$. The isolated wall excitations thus reach the continuum at sufficiently large curvature, although the leading wall remains stable. This change in the spectrum does not establish a bulk phase transition. The static isometry identity \eqref{eq:wardmicro} continues to hold, but the finite-curvature fluctuation energy must include the continuum and cannot be computed by retaining an isolated displacement mode beyond its range of existence.
\section{Microscopic quantum curvature response}\label{sec:loop}
The microscopic fluctuation spectrum determines both the infrared logarithm and the finite one-loop curvature response of the fundamental string. We calculate these contributions from the relative fluctuation determinant of the wall and the homogeneous vacuum, with the dual-photon mass defined by its flat-space pole.

\subsection{Subtraction at fixed flat pole mass}
The semiclassical expansion of the energy per proper length has the form
\begin{equation}\label{eq:expansion}
 \boxed{\sigma(q)=\frac{16Km}{3}\cS(r)+m^2\cD(r)+o_r(m^2),\qquad r=q/m.}
\end{equation}
Here the remainder is understood in the dilute small-circle expansion with matched flat parameters, at fixed $r$ and under the estimates of appendix~\ref{app:matching}. After a rescaling of coordinates by $m$ the reduced action has an overall factor $K/m$. The profile determines the order-$Km$ term; the Gaussian vacuum energy is of order $m^2$. The shift of the profile by the one-loop force does not enter at this order since the leading profile is stationary.

At fixed $\omega,k$ let $G_0^{(1)}=D_0^{-1}$ denote the normal resolvent of the vacuum operator \eqref{eq:D0}. Both the numerator and denominator of the determinant use the same geometry and boundary prescription. The bare relative contribution is $\frac12\int\dd\omega\dd k/(2\pi)^2\sum_j\log\det D_j/\det D_0$. Its first Born term is the tadpole. Subtraction of this term removes the ultraviolet divergence, as in the related flat compact electrodynamics calculation \cite{AharonyBarelSheaffer,Dunne}. At the vacuum of \eqref{eq:dual} there is no cubic vertex, and the one-loop mass shift is momentum independent. The flat pole convention therefore fixes the counterterm by the flat vacuum tadpole. More explicitly, contracting the quartic monopole vertex in the vacuum renormalizes the common cosine coefficient; the equality of the root norms makes the shift the same for each cosine. To the order required its insertion on the wall cancels the first Born term evaluated with the flat coincident propagator. The residual curved tadpole is finite. Writing $G_q(m)$ for the homogeneous coincident propagator of a single massive canonical dual photon on $\R_\tau\times\Hh^2_{1/q}$, we obtain
\begin{align}
 m^2\cD(r)={}&\frac12\int\frac{\dd\omega\dd k}{(2\pi)^2}\sum_{j=1}^2
 \left[\log\frac{\det D_j}{\det D_0}-\Tr_y\left(G_0^{(1)}U_j\right)\right]\notag\\
 &+\frac12\left[G_q(m)-G_0(m)\right]\int_{\R}\dd y\,w(y)(U_1+U_2).\label{eq:determinant}
\end{align}
The trace on the first line uses the unweighted normal measure of \eqref{eq:D0}; the second line uses proper bulk volume. The coincident subtraction uses the same local regulator in the two geometries. An independent local gravitational vacuum counterterm cancels between wall and vacuum. A curvature-dependent microscopic renormalization of the coefficients in \eqref{eq:dual}, if retained, is a separate hard matching correction, not an additional freedom to change the infrared logarithm. At the accuracy of \eqref{eq:expansion} it is suppressed by the hierarchy specified in appendix~\ref{app:matching}.

\subsection{Curved tadpole}
The scalar spectral density per unit area of the hyperbolic plane is $q^2\nu\tanh(\pi\nu)/(2\pi)$, with spatial eigenvalue $q^2(\nu^2+1/4)$ for $\nu\geq0$ \cite{Camporesi}. Integrating the Euclidean time momentum in the massive Green function and using the common short-distance subtraction gives
\begin{align}
 G_q(m)-G_0(m)&=\frac q{4\pi}\bigg[\frac mq-A\notag\\ &\quad-\int_0^\infty\dd\nu\,\frac{\nu[1-\tanh(\pi\nu)]}{\sqrt{\nu^2+A^2}}\bigg],\label{eq:greenmassive}\\
 A&=\sqrt{\frac{m^2}{q^2}+\frac14} .\notag
\end{align}
The term $m/q-A$ follows by subtracting the elementary integral with $\tanh(\pi\nu)$ replaced by one from its flat counterpart. The remaining integral converges exponentially. Its leading large-$A$ moment is $\int_0^\infty\dd\nu\,\nu[1-\tanh(\pi\nu)]=1/24$: expand $2/(\e^{2\pi\nu}+1)$ and integrate, giving $2(2\pi)^{-2}\sum_{n\geq1}(-1)^{n-1}/n^2$. The error in replacing $(\nu^2+A^2)^{-1/2}$ by $A^{-1}$ is bounded by $\nu^2/(2A^3)$. Together with $m/q-A=-q/(8m)+O(q^3/m^3)$ this gives the first limit below. Expansion about $A=1/2$ in the exponentially convergent integral gives the second.
\begin{align}
 G_q(m)-G_0(m)&=-\frac{q^2}{24\pi m}+O(q^4/m^3),\qquad q\ll m,\label{eq:greenweak}\\
 G_q(m)-G_0(m)&=-bq+\frac{m}{4\pi}+O(m^2/q),\qquad q\gg m,\label{eq:greenstrong}\\
 b&=\frac{1}{4\pi}\left[\frac12+\int_0^\infty\dd\nu\,\frac{\nu[1-\tanh(\pi\nu)]}{\sqrt{\nu^2+1/4}}\right].\notag
\end{align}
An independent check of \eqref{eq:greenweak} uses the first diagonal scalar heat-kernel coefficient $R/6=-q^2/3$: the proper-time integral of $(-q^2/3)s\e^{-m^2s}(4\pi s)^{-3/2}$ is $-q^2/(24\pi m)$. The mass is nonzero in this expansion. Extending a massless coincident propagator down to zero momentum would instead produce a term linear in $q$ and would double count the infrared sector of a monopole matching calculation. The flat pole convention requires retaining the second line of \eqref{eq:determinant}; subtracting the curved tadpole as well would change the curvature-dependent mass convention.

\subsection{Relative determinants}
To include the continuum as well as the isolated modes, we define the relative determinants on the full normal line. Let $u_j$ and $u_0$ be decaying solutions of $D_j u_j=0$ and $D_0 u_0=0$ at positive infinity with common asymptotic normalization. The potentials are even, so their full-line determinant ratio is
\begin{equation}\label{eq:jostcurved}
 \frac{\det D_j}{\det D_0}=\frac{u_j(0)u_j'(0)}{u_0(0)u_0'(0)} .
\end{equation}
The logarithmic derivative of \eqref{eq:jostcurved} with respect to an amplitude multiplying $U_j$ at zero amplitude gives $\Tr_y(G_0^{(1)}U_j)$. This representation implements the Born subtraction before the momentum integration and retains both the bound-state and continuum contributions.

\subsection{Weak-curvature response}
In dimensionless variables $p^2=(\omega^2+k^2)/m^2$ and $\eta=r^2$, the flat translation mode in the first color channel gives a scalar Schur complement $p^2+\eta+O(\eta p^2+\eta^2)$. The coefficient of $\eta$ is fixed by \eqref{eq:wardmicro}. The complementary subspace and second color channel remain gapped. Subtracting $\log(1+\eta/p^2)$ for $0<p<1$ before expanding the relative determinant isolates the contribution
\begin{equation}
 \frac{1}{4\pi}\int_0^1 p\,\dd p\,\log(1+\eta/p^2)
 =\frac{(1+\eta)\log(1+\eta)-\eta\log\eta}{8\pi}.
\end{equation}
The remaining determinant has an integrable curvature derivative after this subtraction. The uniform estimates at fixed nonzero $m$ are given in appendix~\ref{app:uniform}. Thus
\begin{equation}\label{eq:finitec}
\cD(r)-\cD(0)=r^2\left[\frac{1}{4\pi}\log\frac1r+b_{\rm w}\right]+o(r^2).
\end{equation}
The coefficient of $q^2\log(m/q)$ in the tension is precisely the one-displacement result of \eqref{eq:universal}. 
\subsection{Evaluation of the finite curvature coefficient}
To determine $b_{\rm w}$, we calculate the curvature derivative of the relative determinant using flat-space normal resolvents. The explicit flat resolvent and first variation of the centered profile $f=f_0+\eta f_1+o(\eta)$, with $f_0=4\arctan\e^u$ and $u=my$, are given in appendix~\ref{sec:detanalytic}. We use $\hat\omega=\omega/m$ and $\hat k=k/m$.
At $\eta=0$ write the dimensionless operators as $L_0=-\partial_u^2+1+p^2$, $L_j=L_0+V_j$, with
\begin{equation*}
 V_j=-2a_j\sech^2u,\qquad a_1=1,\quad a_2=1/3 .
\end{equation*}
Their resolvents $R_0,R_j$ are given by \eqref{eq:ptresolvent} at $\lambda=0,\lambda_j$, where $\lambda_j(\lambda_j+1)=2a_j$ and $\lambda_j>0$. From \eqref{eq:D0} and the curvature dependence of the profile, the first curvature derivatives of the vacuum operator and of its wall insertion are
\begin{equation}\label{eq:dop}
 \begin{aligned}\left.\partial_\eta L_0(\eta)\right|_0&=B_{\hat k}=\tfrac12-\hat k^2u^2,\\ \left.\partial_\eta V_j(\eta)\right|_0&=W_j=-a_j\sin f_0\,f_1.\end{aligned}
\end{equation}
Although $B_{\hat k}$ grows quadratically, it will occur only inside localized relative traces. Differentiate the Born-subtracted determinant at fixed nonzero $p$ using $\partial R_0=-R_0(\partial L_0)R_0$. Cyclicity in the relative traces gives
\begin{align}
 &\partial_\eta\left[\log\frac{\det L_j}{\det L_0}-\Tr(R_0 V_j)\right]_0\notag\\ &\quad=\Tr\big[(R_j-R_0+R_0 V_jR_0)B_{\hat k}\notag\\ &\qquad\quad+(R_j-R_0)W_j\big].\label{eq:trderivative}
\end{align}
The angular average replaces $\hat k^2$ by $p^2/2$; the flat resolvents depend only on $p$. Define
\begin{equation}\label{eq:Tweak}
 \begin{aligned} T(p)=\sum_{j=1}^2\Tr\big[&(R_j-R_0+R_0 V_jR_0)\\ &\times(\tfrac12-\tfrac12p^2u^2)+(R_j-R_0)W_j\big].\end{aligned}
\end{equation}
Each trace is an ordinary normal-coordinate integral of the explicit kernels \eqref{eq:ptresolvent} and their products. The cancellation of the first Born term is manifest in the resolvent identity $R_j-R_0+R_0 V_j R_0=R_0 V_j R_j V_j R_0$. Thus at large $p$ the first term has two localized insertions and the second at least one insertion in addition to $W_j$. Exponential decay of the insertions, including their polynomially weighted moments, gives $T(p)=O(p^{-3})$ at large $p$ after the trace. For example, the large-$p$ relative kernel of three normal resolvents with two potential insertions is of order $p^{-5}$ on the diagonal in the support of the wall; the factor $p^2u^2$ changes the order to $p^{-3}$.

At small $p$, only the first resolvent has a pole. With the normalized zero-mode wavefunction $\psi_0(u)=\sech u/\sqrt2$, $R_1=|\psi_0\rangle\langle\psi_0|/p^2+R_{1,g}$, where $R_{1,g}$ is regular. The static identity \eqref{eq:wardmicro} implies the dimensionless perturbation matrix element $\langle\psi_0|(1/2+W_1)|\psi_0\rangle=1$. This follows either by differentiating the identity in $\eta$ at $k=i q$ or by projecting the derivative of the profile equation. Consequently $T(p)=p^{-2}+O(1)$ at the origin.

The tadpole term has first derivative $1/(9\pi)$ in the dimensionless tension: use $(G_q-G_0)/m=-\eta/(24\pi)+O(\eta^2)$ and $\int (V_1+V_2)\dd u=-16/3$ at $\eta=0$.

Combining the soft integral, the tadpole and the remaining flat resolvent trace gives
\begin{equation}\label{eq:bweak}
 \boxed{\displaystyle b_{\rm w}=\frac{1}{8\pi}+\frac{1}{9\pi}+\frac1{4\pi}\int_0^\infty p\,\dd p\left[T(p)-\frac{\mathbf 1_{(0,1)}(p)}{p^2}\right].}
\end{equation}
Here $\mathbf 1_{(0,1)}$ is the characteristic function of the subtraction interval. Write $T=T_1+T_2$ for the two channel traces and $I_j=\int_0^\infty p\,\dd p\,[T_j(p)-\delta_{j1}\mathbf 1_{(0,1)}(p)/p^2]$. Choosing another positive dimensionless cutoff adds its logarithm to the explicit Gaussian term and subtracts the same logarithm from the integral.

Put $t=\sqrt{1+p^2}$ and $B_t=[1-(t^2-1)u^2]/2$. The free resolvent has kernel $R_t(u,v)=e^{-t|u-v|}/(2t)$. In the reflectionless displacement channel,
\begin{equation}
(R_1-R_t)(u,u)=\frac{\sech^2u}{2tp^2},\qquad \int_{\R}\dd u\,\sech^2u W_1(u)=1.
\end{equation}
Direct convolution gives
\begin{equation}
\Tr(R_t V_1 R_t B_t)=\int_{\R}\dd u\,V_1(u)\left[\frac{1-p^2u^2}{8t^3}-\frac{p^2}{16t^5}\right].
\end{equation}
The first-channel trace and its infrared-subtracted integral consequently reduce to
\begin{equation}\label{eq:I1}
T_1(p)=\frac1{tp^2}-\frac{\pi^2/24+1/4}{t^3}-\frac1{4t^5},\qquad
I_1=\log2-\frac{\pi^2}{24}-\frac13.
\end{equation}
For the second channel let $v=-V_2=2\sech^2u/3$, $W=W_2$, and
\begin{equation}
C_n(t)=R_t^{1/2}(R_t^{1/2}vR_t^{1/2})^nR_t^{1/2}.
\end{equation}
The remaining integral has the absolutely convergent representation
\begin{equation}\label{eq:I2}
I_2=\int_1^\infty t\dd t\left[\sum_{n=2}^\infty\Tr(B_t C_n(t))+\sum_{n=1}^\infty\Tr(W C_n(t))\right].
\end{equation}
The absolute convergence of this representation and bounds on its remainder are established in appendix~\ref{app:bounds}. The normal-coordinate moments and momentum integrals can also be evaluated term by term to give an integral-free series (appendix~\ref{app:series}). With \eqref{eq:I1} and \eqref{eq:bweak},
\begin{equation}
 b_{\rm w}=\frac{\log2+11/18-\pi^2/24+I_2}{4\pi}.\label{eq:finitebw}
\end{equation}
The sign of the finite coefficient can be determined without summing the series, using the positive-operator estimates in appendix~\ref{app:bounds}. The analytic bounds are
\begin{equation}\label{eq:bwbounds}
 \begin{aligned}
 \frac{\log2+3/5-11\pi^2/216}{4\pi}&\leq b_{\rm w}\\
 &\leq\frac{\log2+2/3-\pi^2/72}{4\pi}.
 \end{aligned}
\end{equation}
The lower bound is positive. This sign refers to the finite Gaussian coefficient of the reduced theory in the flat pole-mass convention, not to the full analytic curvature matching. Combining the classical and Gaussian responses gives
\begin{equation}\label{eq:canalytic}
\begin{aligned}\sigma_{\rm cl+G}(q)-\sigma_{\rm cl+G}(0)&=q^2\left[\frac{1}{4\pi}\log\frac mq+\frac{2\pi^2K}{9m}\right.\\ &\qquad\left.+b_{\rm w}\right]+o(q^2).\end{aligned}
\end{equation}
At fixed microscopic coupling additional analytic curvature terms can enter from hard matching and higher orders. They do not change the logarithmic coefficient under the assumptions of section~\ref{sec:universal}.

\section{Conclusions}\label{sec:conclusion}
We have calculated the leading curvature dependence of the tension of a confining string on an ultrastatic spacetime with negative spatial sectional curvature. The spatial isometries fix the leading mass of the transverse displacement modes to the inverse curvature radius $q$. The resulting contribution to the tension is nonanalytic in the curvature, with a logarithmic coefficient $N_\perp/(4\pi)$ that is unchanged by local analytic curvature matching and higher soft loops. For four-dimensional pure Yang--Mills theory with a gapped bulk and only two gapless transverse displacement modes, this gives a coefficient of $1/(2\pi)$ under the assumptions of section~\ref{sec:universal}.

In center-symmetric SU(3) gauge theory with a compact spatial direction, we have obtained the classical curvature response of the fundamental string and its one-loop correction. At fixed matched parameters, the classical tension increases with $q$, while its excess over the neutral Neumann Maxwell tension decreases. The increase in the total tension is therefore accompanied by a reduction in the monopole excess in this comparison sector. The microscopic fluctuation determinant reproduces the infrared logarithm and gives a finite curvature coefficient for which we have obtained an absolutely convergent representation and positive analytic bounds in the flat pole-mass convention.

The logarithmic broadening of the string and the L\"uscher correction to the Wilson energy in flat spacetime originate from the same transverse fluctuations that determine the nonanalytic curvature dependence of its tension. Although the bulk theory is gapped, these fluctuations give rise to a logarithmically divergent curvature susceptibility in the flat-space limit. Its coefficient is related to that of the L\"uscher term and can be determined from combinations of Wilson energies independently of local analytic curvature matching.

\paragraph{Data availability.} No external data or numerical code are required for the analytical results. The finite coefficient is defined by the convergent representations in the text and Appendix~\ref{app:series}.
\appendix
\section{Microscopic matching and semiclassical power counting}\label{app:matching}
The calculation of \eqref{eq:expansion} assumes the standard dilute semiclassical expansion of the center-stable theory. The role of curvature matching is to control the omitted effects in the tension relative to $m^2$, not just relative to its classical value. We summarize the estimates at fixed $0\leq q/m\leq X$, with $X$ finite. All flat hard corrections to the one-event amplitude and to the two-derivative stiffness are included in $m$ and $K$, respectively. A relative perturbative correction to an unmatched tree-level $K$ or fugacity would generally exceed the Gaussian energy and is not an admissible error estimate for \eqref{eq:expansion}.

In a monopole core of radius of order $M_h^{-1}$, normal-coordinate metric variation is of order $q^2/M_h^2$. The corresponding action variation from a stress-tensor insertion is of order $S_0 q^2/M_h^2$, allowing inverse powers of $g_\ell$ in the hard matching. The curvature variation of the gapped determinants and the hard derivative expansion has the same suppression by the hard scales, with the appropriate coupling factors. In the Abelian tail between the core and the matching radius $\mu_b^{-1}$ the magnetic contribution to the action is proportional to $K^{-1}\int\dd^3 x\,|x|^{-4}$. A metric insertion of order $q^2|x|^2$ bounds its response by $O(q^2/(K\mu_b))$. The same order is obtained from the curvature response of the hard-regulated coincident dual-photon propagator. Extending the unscreened tail beyond this matching radius would include soft physics already retained in the reduced action. The gapped soft response is instead computed with the monopole mass, as in \eqref{eq:greenmassive}.

Center symmetry makes the three leading one-event amplitudes equal at $\theta=0$. Perturbative dual shift symmetry forbids a curvature-induced potential without magnetic events. In the dilute expansion with fixed positive $M_f\ell$, independent higher-event harmonics after hard matching have relative suppression $\varepsilon_{\rm events}=\exp[-S_0+o(S_0)]$. This counting excludes treating widely separated monopoles joined by soft photon propagation as an additional local amplitude; those interactions are included in the reduced theory. At the matching scale, connected hard Abelian cumulants of two local event vertices are of order $\zeta^2/(K\mu_b^2)$ by integration of the hard covariance. Their suppression relative to the leading potential is $O(m^2/\mu_b^2)$. These are semiclassical power-counting estimates, using the absence of an additional light holonomy or fermion field. They are not evaluations of finite curved monopole determinants.

Denote $\mathcal Q=\max(m,q)$. The estimates give the following schematic absolute error orders, uniform at fixed $X$ within the dilute saddle expansion:
\begin{align}
 |\delta\sigma_{\rm hard}|&\lesssim_X Km\left[P(g_\ell^{-1})\frac{\mathcal Q^2}{M_h^2}+\frac{q^2}{K\mu_b}\right.\notag\\ &\quad\left.+\frac{m^2}{\mu_b^2}+\varepsilon_{\rm events}\right]+O_X(m^3/\mu_b),\label{eq:harderror}\\
 \delta\sigma_{\rm soft}^{(2+)}&=O_X(m^3/K)\quad\text{up to matching logarithms} .\label{eq:softerror}
\end{align}
Here $P$ denotes a polynomial allowing inverse-coupling factors of gapped matching, including $S_0$. The last hard term includes the high-momentum tail of the Born-subtracted soft determinant (power counting after its local subtraction). A microscopic contribution assigned independently to the arbitrary dual auxiliary sheet would violate its deformations by compact-field identifications; source-local contacts contribute to the intercept. Local vacuum terms cancel from the normalized Wilson loop. 

The loop orders in \eqref{eq:softerror} follow from the prefactor $K/m$ of the reduced action after rescaling to soft units. In applying this counting, single-vertex ultraviolet self-contractions are included in the flat normalization of the common monopole amplitude (equivalently, one may normal-order the monopole vertices with the flat reference covariance and match to the flat pole mass). They are not additional soft loop corrections proportional to powers of $\mu_b/K$. The curvature-dependent part of a coincident contraction is retained, as in \eqref{eq:determinant}. After the local subtractions, diagrams with momenta of order $m$ have the indicated loop suppression, up to matching logarithms. At weak curvature the gapped normal modes may be separated from the displacement mode at a fixed fraction of $m$. The displacement sector has the Gaussian leading kernel and higher-soft-degree interactions of section~\ref{sec:universal}; its vacuum graphs have no inverse-power infrared enhancement as $q/m\to0$. Thus the loop counting does not require a nonzero curvature gap.

In \eqref{eq:harderror} divide by $m^2$: the first term scales as $P(g_\ell^{-1})Km/M_h^2$, the tail term as $q^2/(m\mu_b)=O_X(m/\mu_b)$, the third as $Km/\mu_b^2$, and the event term as $(K/m)\varepsilon_{\rm events}$. All vanish with the semiclassical hierarchy \eqref{eq:hierarchy}--\eqref{eq:exponential}, as do the higher-loop orders even with fixed-order matching logarithms. Under this power counting, \eqref{eq:expansion} holds with a remainder $o_X(m^2)$.

The estimates pertain to the specified asymptotic expansion, not to arbitrary finite microscopic coupling or an uncontrolled large-curvature extrapolation. A numerical error budget at a given $g_\ell$ would require the actual hard matching coefficients. In particular the large-$r$ expansions are limits of the reduced-theory functions; to implement them microscopically one must take the semiclassical limit with a fixed (possibly large) $r$ first or independently check the hierarchy for growing $r$. In the weak-curvature limit at fixed coupling, hard terms analytic in $q^2$ can shift the finite coefficient $c(m)$ but do not change the universal logarithm.

\section{Normal wall and classical response}\label{app:wall}
\subsection{Wilson slope}
For positive fugacity the compact potential in \eqref{eq:dual} has an isolated vacuum on the target torus (the lifts differ by $2\pi$ weights). Outside the regulated sources a finite-energy field approaches this vacuum on a sequence of outer circles. To see this, let $U$ be the nonnegative potential and $s$ the arclength on a circle. The coarea formula supplies radii tending to infinity on which the integrated tangential-gradient and potential energy tends to zero. The inequality
\begin{equation}\label{eq:traceineq}
 \frac K2|\partial_s\boldsymbol\varphi|^2+U\geq\sqrt{2KU}\,|\partial_s\boldsymbol\varphi|
\end{equation}
assigns a positive lower bound to an excursion from the vacuum to any fixed distance in the compact target. Since the circles have growing length, small integrated potential also ensures a point close to the vacuum. The compact field therefore tends uniformly to the vacuum on this sequence. In the conformal disk the gradient has finite Dirichlet integral outside the source cores, giving the constant compact boundary trace. We use the lifts of this trace on the two sides of a cut connecting the charges.

In the coordinates \eqref{eq:fermi}, the static energy is
\begin{equation}
 \int\dd x\dd y\, w(y)\left[\frac K2\left(|\partial_y\boldsymbol\varphi|^2+w^{-2}|\partial_x\boldsymbol\varphi|^2\right)+U(\boldsymbol\varphi)\right].
\end{equation}
For almost every normal slice of finite energy, the lift at either end has a limit: the gradient bound and $\int\dd y/w=\pi/q$ imply integrability of its total variation. Finite potential energy places the limits at vacuum copies. A slice between the sources closed by an outer arc in the vacuum sector encloses one source. Its two limiting lifts thus differ by fundamental winding modulo the root lattice. Dropping the nonnegative longitudinal-gradient term bounds the energy below by the minimum normal-wall energy times the separation, apart from regulated neighborhoods of the endpoints. For an upper bound, truncate a minimizing normal profile to the vacuum copies outside a finite width, extend it along the segment, and join it to bounded endpoint caps. At fixed width the cap energies are independent of the separation by homogeneity; take the large-separation limit before increasing the width. The upper and lower bounds give the same slope. This proves the reduction for the leading classical positive-fugacity energy in the finite-energy sector, rather than imposing an infinite wall as an extra variational restriction. The flat proof uses the same vacuum and winding argument, with the ordinary flat wall.

The two-component minimization also reduces exactly to a scalar one at this order for a fundamental string. Write $b_{ij}=\varphi_i-\varphi_j$. The identity $\sum_{i<j}|\partial_y b_{ij}|^2=3|\partial_y\boldsymbol\varphi|^2$ decomposes the energy into three nonnegative scalar terms. Any nontrivial center winding requires at least two of the three differences to wind by a nonzero integral multiple of $2\pi$; each costs at least the one-period scalar minimum, since one can truncate an additional winding at its first period. Both minima can be attained together on the path $\boldsymbol\varphi=\boldsymbol\mu f$, for which $b_{12}=b_{13}=f$, $b_{23}=0$. Thus allowing root-lattice screening and arbitrary two-field paths does not lower the scalar minimum in \eqref{eq:wallfunctional}.

\subsection{Centered minimizing wall}
For $q>0$, the change of variables in \eqref{eq:Sfunctional} gives existence by weak $H^1$ compactness at fixed traces and lower semicontinuity. The harmonic profile $f=\pi+2\vartheta$ has finite energy.
For the minimizing monotone wall define $H=f'^2/2-m^2(1-\cos f)$. From \eqref{eq:wallode}, $H'=-q\tanh(qy)f'^2$; $H$ vanishes at both infinities and is nonnegative between them. Any turning point strictly inside $0<f<2\pi$ is therefore excluded. Interior contact with either endpoint value and zero derivative would give a constant solution by uniqueness of the initial-value problem. The solution is increasing and its tails are proportional to $\e^{-\beta|y|}$, where $\beta=(q+\sqrt{q^2+4m^2})/2$.

For $m,q>0$ the first relative correction to either tail is $b_1\e^{-2q|y|}$, with $b_1=-\beta/(2\beta+q)$. It follows by inserting the linearized tail into \eqref{eq:wallode}; the cubic nonlinearity is of higher order because $\beta>q$. To compare two increasing solutions $f_1,f_2$, translate $f_1(y+h)$ above $f_2(y)$ using a sufficiently large positive $h$, which is possible by the tail asymptotics. Decrease $h$ to a first possible contact. At positive $h$, a finite tangency is incompatible with the equation: the residual of the shifted solution in the original equation is $[q\tanh(qy)-q\tanh(q(y+h))]f_1'(y+h)<0$, while at tangency from above the difference of residuals is nonnegative. A tie of leading tail amplitudes at infinity also fails at positive $h$ by the sign of the subleading coefficient $b_1$. Thus no positive limiting shift is required. Interchange of the two solutions gives equality. Reflection $f(y)\mapsto2\pi-f(-y)$ is a symmetry, so the unique profile has $f(0)=\pi$. At zero curvature the translation degeneracy is fixed by the same central condition.

\subsection{Monotonicity and asymptotic excess}
The Maxwell minimum is $\cS_M=\pi r/4$. On the right half set $s=a-\vartheta$, $z(s)=[2\pi-f(a-s)]/2$. Then
\begin{equation}
z(0)=0,\quad z(a)=a,\quad z''=\lambda\frac{\sin z\cos z}{\sin^2s}.
\end{equation}
In the interior $z''>0$ and $0<z(s)<s$. Near $s=0$, $z=O(s^\nu)$, $z'=O(s^{\nu-1})$, with $\nu=(1+\sqrt{1+4\lambda})/2>1$. Define $Y=\sin^2z/\sin^2s$ and $E=\cS-\pi r/4$. Then
\begin{align}
E(r)&=\frac r2\int_0^a\dd s\,[(z'-1)^2+\lambda Y],\\
E'(r)&=\frac12\int_0^a\dd s\,[(z'-1)^2-\lambda Y].
\end{align}
The second relation is differentiation on the stationary profile. Coercivity, compactness and uniqueness imply convergence of minimizers as $r$ varies over a compact positive interval. Comparing their functional values on each other's minimizers gives the same derivative from either side.

Let $H=z'^2-\lambda Y$ and $\rho=z/s$. The field equation gives $H(0)=0$ and $H'=2(\tan z/\tan s)z''$. Integrating and using $\rho(a)=1$, $\rho(0)=0$ yields
\begin{align}
\int_0^a H\dd s&=2\int_0^a\dd s\,(a-s)\frac{\tan z}{\tan s}z'',\\
2\int_0^a\dd s\,(a-s)\rho z''&=a-2\int_0^a\dd s\,(a-s)s(\rho')^2.
\end{align}
Since $\tan s/s$ increases strictly, $\rho>\tan z/\tan s$ in the interior. Hence
\begin{equation}
E'(r)=-\int_0^a\dd s\,(a-s)\left[s(\rho')^2+\left(\rho-\frac{\tan z}{\tan s}\right)z''\right]<0.
\end{equation}
Also $H>0$ in the interior, giving $E'>-a/2$.
At $r\to0$, $E\to1$. At $r\to\infty$ the trial $z=s$ bounds the minimized integral above by $\lambda a$, so $z\to s$ uniformly; dominated convergence gives $\int_0^aY\dd s\to a$. The integral divided by $\lambda$ lies between $\int_0^aY\dd s$ and $a$. Restoring units in these limits and inequalities gives \eqref{eq:monotone} and \eqref{eq:excessineq}.

\section{Microscopic fluctuation determinant}\label{app:det}
\subsection{Flat resolvents and wall-profile variation}\label{sec:detanalytic}
At $q=0$ the two wall potentials are $U_j=-m^2\lambda_j(\lambda_j+1)\sech^2(my)$, where
\begin{equation}
 \lambda_1=1,\qquad \lambda_2=\frac{\sqrt{33}-3}{6} .
\end{equation}
For $s=\sqrt{1+(\omega^2+k^2)/m^2}$ the relative Jost determinant is
\begin{equation}\label{eq:jostflat}
 J_\lambda(s)=\frac{\Gamma(s)\Gamma(s+1)}{\Gamma(s-\lambda)\Gamma(s+\lambda+1)} .
\end{equation}
This follows by solving the P\"oschl--Teller equation with the decaying normalization at positive infinity and using the Wronskian with the left-decaying solution. Its first Born term is $-\lambda(\lambda+1)/s$. Since $G_q-G_0$ vanishes at $q=0$, \eqref{eq:determinant} becomes
\begin{equation}\label{eq:flatD}
 \cD(0)=\frac1{4\pi}\sum_{j=1}^2\int_1^\infty\dd s\left[s\log J_{\lambda_j}(s)+\lambda_j(\lambda_j+1)\right].
\end{equation}
For $\lambda_1=1$, $J_1=(s-1)/(s+1)$. The primitive of $s\log J_1+2$ is $(s^2-1)\log J_1/2+s$, whose limits at infinity and at one are zero and one, giving $-1$. The translation zero at $p=0$ is treated as a collective coordinate and its logarithm is integrable in the energy density.
At $q=0$, set $u=my$ and $p^2=(\omega^2+k^2)/m^2$, and put $s=\sqrt{1+p^2}$. For $\lambda(\lambda+1)=2$ or $2/3$ the right-decaying solution of the dimensionless normal equation is
\begin{equation}\label{eq:ptjost}
 h_\lambda(u;s)=\e^{-su}\,{}_2F_1\left(-\lambda,1+\lambda;1+s;\frac{1-\tanh u}{2}\right).
\end{equation}
The connection formula at $u\to-\infty$ gives the coefficient of $\e^{-su}$ as $J_\lambda(s)$ of \eqref{eq:jostflat}. Its Wronskian with the left-decaying solution consequently gives both the relative determinant and the normal resolvent
\begin{equation}\label{eq:ptresolvent}
 R_\lambda(p;u,v)=\frac{h_\lambda(-\min(u,v);s)h_\lambda(\max(u,v);s)}{2s J_\lambda(s)} .
\end{equation}
This normalization reduces to $\e^{-s|u-v|}/(2s)$ for $\lambda=0$. The first Born term follows by integrating $-\lambda(1+\lambda)\sech^2u/(2s)$ over the line. In the translational channel the determinant at $p=0$ is understood by continuity from $p>0$.

Use dimensionless normal coordinate $u=my$, momenta $\hat\omega=\omega/m$, $\hat k=k/m$ and $p^2=\hat\omega^2+\hat k^2$. In this subsection primes on profiles denote $u$ derivatives. Let $\eta=r^2$; the centered saddle is $f=f_0+\eta f_1+o(\eta)$ with $f_0=4\arctan\e^u$. The first shape variation can be written directly as
\begin{equation}\label{eq:f1explicit}
 \begin{aligned} f_1(u)&=\sech u\int_0^u \dd t\,\cosh t\,v(t),\\ v(t)&=2\cosh t\,[\log(2\cosh t)-t\tanh t].\end{aligned}
\end{equation}
Indeed $A f_1=v$ and $A^\dagger v=u f_0'$, with $A=\partial_u+\tanh u$, the dimensionless version of the factor in \eqref{eq:PT}. The chosen solution is odd and decays at both ends.

\subsection{Convergence and bounds on the massive-channel integral}\label{app:bounds}
Positivity of the flat translation Hamiltonian gives $\|R_t^{1/2}vR_t^{1/2}\|\leq1/3$ for $t\geq1$. Thus $C_n\leq3^{j-n}C_j$ for $n\geq j$. Also $C_2\leq(v_\infty/t^2)C_1$ with $v_\infty=2/3$. Free convolution gives
\begin{align}
\int_1^\infty t\dd t\,\Tr(|B_t|C_2)&\leq C_B=v_\infty(v_1/20+v_2/12),\\
\int_1^\infty t\dd t\,\Tr(W C_1)&\leq C_W=\frac{v_\infty}{4}\int_{\R} W\dd u,
\end{align}
where $v_1=\int v=4/3$, $v_2=\int u^2v=\pi^2/9$ and $W\geq0$. Equation~\eqref{eq:f1explicit} gives $\int W=\pi^2/9$: integrating by parts gives $\int W_1=\int \sech u A f_1=2\int[\log(2\cosh u)-u\tanh u]\dd u=\pi^2/3$. Truncating both sums at $N\geq2$ has error bounded by
\begin{equation}
|I_2-I_{2,N}|\leq\frac{3^{1-N}C_B+3^{-N}C_W}{1-1/3}.
\end{equation}
This is a bound on the series remainder, not on numerical quadrature.

The sign of this finite coefficient can be obtained without summing the series. In \eqref{eq:I2}, put $C_{\geq j}=\sum_{n\geq j}C_n$. The positive operator bounds above imply $C_{\geq1}\leq3 C_1/2$ and $C_{\geq2}\leq3v_\infty C_1/(2t^2)$. From the free kernel,
\begin{align}
 \Tr C_1&=\frac{v_1}{4t^3},&
 \Tr(u^2 C_1)&=\frac{v_2}{4t^3}+\frac{v_1}{8t^5},\notag\\
 C_1(u,u)&\leq\frac{v_\infty}{4t^3}.
\end{align}
These relations follow by integrating $\e^{-2t|u-u^{\prime}|}v(u^{\prime})/(4t^2)$, using its zeroth and second moments $1/t$ and $1/(2t^3)$. Since $W\geq0$ and $B_t=1/2-(t^2-1)u^2/2$, keeping only the negative contribution gives a lower bound, and keeping only the positive contributions gives an upper bound. Integration in $t$ gives
\begin{align}
 -v_\infty\left(\frac{v_2}{8}+\frac{v_1}{80}\right)
 &\leq I_2\notag\\
 &\leq v_\infty\left(\frac{v_1}{16}+\frac38\int W\dd u\right).
\end{align}
Inserting the moments stated above yields \eqref{eq:bwbounds}.

\subsection{Uniform curvature limit of the relative determinant}\label{app:uniform}
In dimensionless variables put $\eta=r^2$, $h_\eta(u)=\sech^2(\sqrt\eta u)$. The vacuum and wall operators are
\begin{align}
B_\eta&=-\partial_u^2+1+\hat\omega^2+\eta/4+(\hat k^2+\eta/4)h_\eta,\\
H_{j,\eta}&=B_\eta+V_{j,\eta},\qquad V_{j,\eta}=a_j(\cos f_\eta-1).
\end{align}
For sufficiently small $\eta\geq0$, the estimates
\begin{equation}\label{eq:uniformlocal}
|V_{j,\eta}|+|\partial_\eta V_{j,\eta}|\leq C e^{-c|u|},\qquad |\partial_\eta B_\eta|\leq C(1+p^2)(1+u^2)
\end{equation}
hold with fixed $c>0$. The second uses $|\partial_\eta h_\eta|\leq u^2$. For the first, on the odd subspace the flat inverse of $-\partial_u^2+\cos f_0$ is bounded in exponentially weighted norms with exponent below one; its half-line Dirichlet kernel uses $\sech u$ and $\sech u\int_0^u\cosh^2t\dd t$. In the profile equation $b_\eta=\sqrt\eta\tanh(\sqrt\eta u)$ obeys $|b_\eta|\leq\min(\sqrt\eta,\eta|u|)$. The perturbation $b_\eta\partial_u$ has small operator norm, its source on the flat profile is $O(\eta)$, and the nonlinear remainder is quadratic. Contraction gives $f_\eta-f_0=O(\eta)$ in the weighted norm. Differentiation uses the same odd inverse in a slightly weaker weight, since $|\partial_\eta b_\eta|\leq |u|$, and the derivative converges there to the solution in \eqref{eq:f1explicit}.

Write $R_{0,\eta}=B_\eta^{-1}$, $R_{j,\eta}=H_{j,\eta}^{-1}$ and $F_{j,\eta}=\log\det_2(1+R_{0,\eta}V_{j,\eta})$, where the modified determinant subtracts the first Born trace (equivalently use the self-adjoint symmetrized kernel). For $p>0$,
\begin{align}
\partial_\eta F_{j,\eta}=\Tr\big[&R_{0,\eta}V_{j,\eta}R_{j,\eta}V_{j,\eta}R_{0,\eta}\partial_\eta B_\eta\notag\\
&+(R_{j,\eta}-R_{0,\eta})\partial_\eta V_{j,\eta}\big].\label{eq:unifderivative}
\end{align}
The localized factors are Hilbert--Schmidt with the required polynomial weights. At small $p$ only the first channel is singular. Let $H^*_\eta=H_{1,\eta}(0,i\sqrt\eta)$; its positive normalized null vector is proportional to $\cosh^{1/2}(\sqrt\eta u) f_\eta'$. Its difference from $H^*_0$ is $O(\eta)$ in operator norm, so the null vector differs from $\psi_0=\sech u/\sqrt2$ by $O(\eta)$ and $\langle\psi_0,H^*_\eta\psi_0\rangle=O(\eta^2)$. Set $P=|\psi_0\rangle\langle\psi_0|$ and $Q=1-P$. Since
\begin{equation}
H_{1,\eta}=H^*_\eta+\hat\omega^2+(\hat k^2+\eta)h_\eta,
\end{equation}
the complement and $H_{1,\eta}+P$ have a uniform positive gap. On bounded momentum intervals the off-diagonal vector $QH_{1,\eta}\psi_0$ is $O(\eta)$ because $\|(1-h_\eta)\psi_0\|=O(\eta)$. The scalar Schur complement is $s_\eta=p^2+\eta+O(\eta p^2+\eta^2)$ with $s_0=p^2$. In particular, writing $s_\eta=p^2+\eta+\mathcal E_\eta$, one has $|\mathcal E_\eta|\leq C\eta(p^2+\eta)$ uniformly on the small-momentum interval. For sufficiently small $\eta$ this implies
\begin{equation*}
 \left|\log\frac{s_\eta}{p^2+\eta}\right|\leq C'\eta,
\end{equation*}
so the subtracted logarithm has a uniformly bounded curvature difference quotient. The rank-one determinant identity gives $F_{1,\eta}=F^\sharp_{1,\eta}+\log[s_\eta/(1+s_\eta)]$, where $F^\sharp$ adds $P$ but retains the original Born subtraction. Its derivative is bounded on bounded momentum intervals: replace $V$ by $V+P$ in the first trace of \eqref{eq:unifderivative} and subtract $\Tr(R_0PR_0\partial_\eta B)$ to preserve the original subtraction. The free kernel bound $|R_{0,\eta}(u,v)|\leq e^{-|u-v|}/2$, the gapped inverse and \eqref{eq:uniformlocal} bound these traces by weighted Hilbert--Schmidt factorization. The second channel has the same estimate without a projection. After subtraction of $\log(1+\eta/p^2)$, the first-channel difference quotient is therefore bounded uniformly for $0<p<1$.

At large $p$ both potentials have a uniform positive pointwise lower bound: outside a fixed interval use the wall tails, and inside use $\hat\omega^2+\hat k^2h_\eta$. One-dimensional Green-function comparison gives global bounds $Ce^{-c_0|u-v|}$. For $L_p=A_0\log p$, on $|u|\leq2L_p$ the potentials are bounded below by $c_1 M_p^2$, $M_p=p^{9/10}$, when $\eta_0$ is chosen sufficiently small that $1-2A_0\sqrt{\eta_0}\geq9/10$. Dirichlet comparison on this interval and the exponentially suppressed boundary correction give a full-line kernel bound $CM_p^{-1}e^{-c_2M_p|u-v|}+O(e^{-c_3 M_p L_p})$ for $|u|,|v|\leq L_p$. In the first trace of \eqref{eq:unifderivative}, three kernels and two difference integrations give $O(M_p^{-5})$ after a localized integration; $\partial_\eta B_\eta$ costs at most $O(p^2(1+\log^2 p))$. The second trace gives $O(M_p^{-3})$ by the resolvent identity. Regions outside the restricted intervals have bounds $C(1+p^2)e^{-c_4 L_p}$ using the global kernel and the wall tails. Choose $c_4 A_0>6$ before reducing $\eta_0$. It follows that
\begin{equation}
|\partial_\eta F_{j,\eta}|\leq C p^{-5/2}(1+\log^2 p),
\end{equation}
which is integrable against $p\dd p$ uniformly in the momentum angle. For fixed $p>0$, local convergence of the bounded potentials and the fixed-$p$ gap give strong resolvent convergence, and the weighted localized factors converge in Hilbert--Schmidt norm. Thus the traces converge to the flat derivatives. The small-momentum subtraction and large-momentum majorant permit dominated convergence for the difference quotient in \eqref{eq:finitec}.
\subsection{Integral-free representation of the finite coefficient}\label{app:series}
We reduce the remaining massive-channel integral to a series of elementary constants. All coefficients are specified by finite algebraic recurrences and the beta integral.

Write $g=2/3$, $z=(1-\tanh u)/2$ and $t=\sqrt{1+p^2}$. Expand the hypergeometric factor in \eqref{eq:ptjost} as
\begin{align}
 F_t(z)&=1-\sum_{n\geq1}c_n(t)z^n,\\
 c_1(t)&=\frac{g}{t+1},\\
 c_{n+1}(t)&=\frac{n(n+1)-g}{(n+1)(t+n+1)}c_n(t).
\end{align}
All $c_n$ are positive for $t\geq1$. With $A(t)=\sum_{n\geq1}c_n(t)$, Gauss summation gives $J_{\lambda_2}(t)=1-A(t)$. Define $S_d(z)=1-z^d-(1-z)^d$ and
\begin{align}
 N_d&=c_d S_d+\sum_{n=1}^{d-1}c_nc_{d-n}z^n(1-z)^{d-n},\\
 H_d&=N_d+\sum_{n=1}^{d-2}c_n H_{d-n},\qquad d\geq2.
\end{align}
The sum of the $H_d$ is the numerator of the relative diagonal resolvent divided by $1-A$. Indeed, multiplying the two hypergeometric factors in \eqref{eq:ptresolvent} and subtracting $J_{\lambda_2}$ gives
\begin{equation}\label{eq:seriesdiag}
 R_2(u,u)-\frac{1}{2t}=\frac{1}{2t}\sum_{d\geq2}H_d(t,z).
\end{equation}
Each $H_d$ is a symmetric nonnegative polynomial in $z$ on $[0,1]$, vanishes at the endpoints, and has coefficients rational in $t$.

For such polynomials define $M_j[P]=\int_{\R}\dd u\,u^jP(z)$ ($j=0,2$) and $M_W[P]=\int_{\R}\dd u\,W(u)P(z)$. The change of variables gives $|\dd u|=\dd z/[2z(1-z)]$ and $u=\tfrac12\log[(1-z)/z]$. The first two moments on $P_{nm}=z^n(1-z)^m$, $n,m\geq1$, are
\begin{align}
 M_0[P_{nm}]&=\tfrac12\mathrm B(n,m),\\
 M_2[P_{nm}]&=\frac{\mathrm B(n,m)}8\big[(H_{n-1}^{(1)}-H_{m-1}^{(1)})^2\notag\\
 &\quad+\pi^2/3-H_{n-1}^{(2)}-H_{m-1}^{(2)}\big],
\end{align}
where $H_j^{(s)}=\sum_{a=1}^j a^{-s}$ and $H_0^{(s)}=0$. These formulas follow by differentiating the beta integral, and apply by linearity to the polynomial basis (one may factor out $z(1-z)$ first).

To obtain the wall moment, put $h(z)=-z\log z-(1-z)\log(1-z)$. The identity $\log(2\cosh u)-u\tanh u=h(z)$ and \eqref{eq:f1explicit} give
\begin{equation}
 W(z)=\frac23 z(1-z)(1-2z)
 \int_z^{1/2}\frac{h(w)\dd w}{w^2(1-w)^2}.
\end{equation}
For a symmetric endpoint-vanishing polynomial $P$, define $Q_P(z)=\int_0^z(1-2w)P(w)\dd w$. Symmetry implies $Q_P(1)=0$; both endpoints are double zeros. Hence $Q_P=z^2(1-z)^2\widetilde Q_P$ with $\widetilde Q_P$ polynomial. Integration by parts gives
\begin{equation}
 M_W[P]=\frac13\int_0^1\dd z\,\widetilde Q_P(z)h(z).
\end{equation}
The boundary term vanishes even with the logarithmic growth of the inner integral. If $\widetilde Q_P=\sum_k a_k z^k$, the remaining integral is
\begin{equation}
 M_W[P]=\frac13\sum_k a_k\left[\frac{1}{(k+2)^2}
 +\frac{H_{k+2}^{(1)}-1}{(k+1)(k+2)}\right].
\end{equation}
In particular, $P=z(1-z)$ gives $M_0=1/2$, $M_2=\pi^2/24$ and $M_W=1/12$.

The low-degree terms must be integrated together with the Born subtraction. They satisfy $H_2+H_3=z(1-z)L(t)$, where
\begin{align}
 L(t)&=2c_2+c_1^2+3c_3+3c_1c_2+c_1^3\notag\\
 &=\frac{32}{27(t+3)}-\frac{64}{27(t+2)}
 +\frac{32}{27(t+1)}\notag\\
 &\quad+\frac4{3(t+1)^2}+\frac8{27(t+1)^3}.
\end{align}
In the momentum measure $t\dd t$, the Born term to be subtracted is
\begin{equation}
 B_{\rm Born}(t)=\frac{v_1-(t^2-1)v_2}{8t^2}
 -\frac{(t^2-1)v_1}{16t^4},
\end{equation}
with $v_1=4/3$ and $v_2=\pi^2/9$. The expansion $L=4/(3t^2)-100/(9t^4)+O(t^{-5})$ ensures integrability of the grouped low-degree contribution. For completeness the integrand after grouping is
\begin{align}
 &\left(\frac16-\frac{\pi^2(t^2-1)}{96}\right)L(t)-B_{\rm Born}(t)\notag\\
 &=\frac{8(2-\pi^2)}{81(t+3)}+\frac{2(3\pi^2-16)}{81(t+2)}\notag\\
 &\quad+\frac{2(8+\pi^2)}{81(t+1)}+\frac{\pi^2+36}{162(t+1)^2}\notag\\
 &\quad+\frac4{81(t+1)^3}-\frac{6+\pi^2}{72t^2}-\frac1{12t^4}.
\end{align}
The simple-pole coefficients sum to zero; integrating their logarithms and the remaining powers gives
\begin{align}
 I_{\rm low}&=\int_1^\infty\dd t\left[\left(\frac16-\frac{\pi^2(t^2-1)}{96}\right)L(t)
 -B_{\rm Born}(t)\right]\notag\\
 &=\frac{14\pi^2-48}{81}\log2
 +\frac{32-6\pi^2}{81}\log3\notag\\
 &\quad+\frac{4-7\pi^2}{648}.
\end{align}
For $d\geq4$ put
\begin{equation}
 \mathcal R_d(t)=\tfrac14 M_0[H_d]-\tfrac{t^2-1}{4}M_2[H_d]+\tfrac12 M_W[H_d].
\end{equation}
Each is a rational function with coefficients in $\mathbb Q+\pi^2\mathbb Q$, decays as $O(t^{2-d})$ at fixed $d$, and has poles only at negative integers. Write its partial fractions as $\mathcal R_d=\sum_{j,\nu}a_{d,j,\nu}(t+j)^{-\nu}$. The simple-pole coefficients sum to zero, and the integral is
\begin{align}
 K_d={}&-\sum_j a_{d,j,1}\log(j+1)\notag\\
 &+\sum_{j,\nu\geq2}\frac{a_{d,j,\nu}}{(\nu-1)(j+1)^{\nu-1}}.
\end{align}
We thus obtain
\begin{equation}\label{eq:integralfree}
 \boxed{I_2=I_{\rm low}+\sum_{d=4}^\infty K_d.}
\end{equation}
This expression involves no continuous quadrature and no numerical spectral input.

For convergence, $c_n(t)\leq g\,\mathrm B(n,t+1)$ follows from the recurrence, so $A(t)\leq g/t\leq2/3$ and $c_n(1)\leq g/[n(n+1)]$. Since $0\leq S_n\leq\min(1,nz,n(1-z))$, its $(1+u^2)$ moment is $O((1+\log n)^3)$. Mixed monomials are bounded by $z(1-z)$, and $W$ is bounded. These estimates and the geometric series in $A$ bound the weighted moments of $\sum H_d$ on compact momentum intervals. For $n\geq4$,
\begin{equation*}
 c_n(t)\leq c_n(1)\prod_{j=1}^{4}\frac{1+j}{t+j},
\end{equation*}
so terms containing such a coefficient give $O(t^{-4})$ after summing with the moment weights. Terms containing only $c_1,c_2,c_3$ in $\sum_{d\geq4}H_d$ have total degree at least four and obey the same bound by geometric summation. Thus $\sum_{d\geq4}|\mathcal R_d(t)|=O(t^{-2})$ at infinity and is bounded on compact intervals. Absolute integrability justifies the interchange in \eqref{eq:integralfree}. The representation is an absolutely convergent series, not a finite closed form.

\end{document}